\documentclass[twocolumn,10pt,aps,prb,notitlepage,showpacs,floatfix,unsortedaddress,,citeautoscript]{revtex4-2}
\usepackage{amsmath,amssymb,amstext,graphicx,bm}
\usepackage{graphicx,color,bm}
\usepackage[english]{babel}
\usepackage{dsfont}
\usepackage{epsfig}

\newcommand{\tg}{\widetilde\gamma}
\newcommand{\dd}{\,\mathrm d}

\begin{document}

\title{A simple experimental method for probing the topology of semimetals}
\author{Alexander Khaetskii}
\email{khaetskii@gmail.com}

\affiliation{Department of Physics,  Wright State University, Dayton, OH 45435, USA}
\date{\today}

\begin{abstract}
We propose a simple experimental method to probe the topology of semimetal materials. We use $\alpha$-Sn thin films grown on the CdTe substrates as a motivating example.  Because of the lattice constants difference $\alpha$-Sn film undergoes a tensile strain in the normal direction, which leads to formation of the Dirac semimetal phase.   As the Fermi level is tuned the Lifshitz topological transition can occur at some critical energy when the number of the pockets at the Fermi surface jumps abruptly. This leads to a jump of the Shubnikov-de Haas  oscillation frequency by a factor of two for a particular magnetic-field orientation.  We discuss the role of magnetic breakdown which smears the abrupt jump. This type of topological transition does not occur in the topological insulator phase of  $\alpha$-Sn film, when the sign of the applied strain is opposite. 
\end{abstract}
\pacs{75.47.-m, 03.65.Vf, 72.20.My}
\maketitle
\section{Introduction}

Strained films of the $\alpha$-Sn (gray tin) have been receiving increasing attention recently as an
attractive, single element platform for studies of transport phenomena in Dirac semimetals (DSMs). One of these is the negative magnetoresistance (MR) observed in the films of $\alpha$-Sn grown on CdTe substrate   \cite{Polacz,Phan}, which has been increasingly investigated as a possible manifestation of the chiral anomaly \cite{Adler,Bell}. 
(Similar systems were experimentally studied also in Refs. (\cite{Basnet,Li} but with the results different from the ones observed in \cite{Polacz,Phan}). 
Due to the lattice constants difference $\alpha$-Sn thin film grown on the CdTe substrate undergoes a bi-axial compressive in-plane strain (a tensile uni-axial strain in the direction normal to the film), which leads to formation of the Dirac semimetal phase. 
 In a Dirac semimetal, the effect is expected to produce a strong enhancement of conductance with magnetic field oriented
along the electric current direction \cite{Burkov,Spivak}. 

It seems the Fermi levels of the samples used in \cite{Polacz,Phan} were far outside of the relatively narrow window of the linear part of the spectrum near the Dirac point where the chiral effects are expected to be prominent.  Thus the mechanisms responsible for the observed negative MR in $\alpha$-Sn are not related to the chiral anomaly. (Some experimental facts observed in Ref. \cite{Phan} unambiguously demonstrate it).  Therefore, the future studies aiming to identify a connection between the chiral anomaly and the negative MR will likely require sample designs that enable Fermi energy tuning. In this respect, it is important to investigate magnetotransport effects which strongly depend on the Fermi level location, and whose observations can  help to identify this location. 

The aim of this manuscript is to describe one of such effects. We note that topology of the Fermi surface can strongly depend on the Fermi level position,  
this is the so-called Lifshitz topological transition \cite{Lifshitz}  is a continuous change in the topology of the Fermi surface that occurs when the Fermi energy passes through a critical value associated with a van Hove singularity or a saddle point in the band structure.
The latter case, when the number of pockets at the Fermi surface is abruptly changed at a critical saddle point energy, is considered here. 
This topological transition can be detected by the Shubnikov de Haas (SdH) oscillations in a weak magnetic field. 

\begin{figure}[!ht]%%%
\vspace{0pt}\includegraphics[width=1.1 \columnwidth]{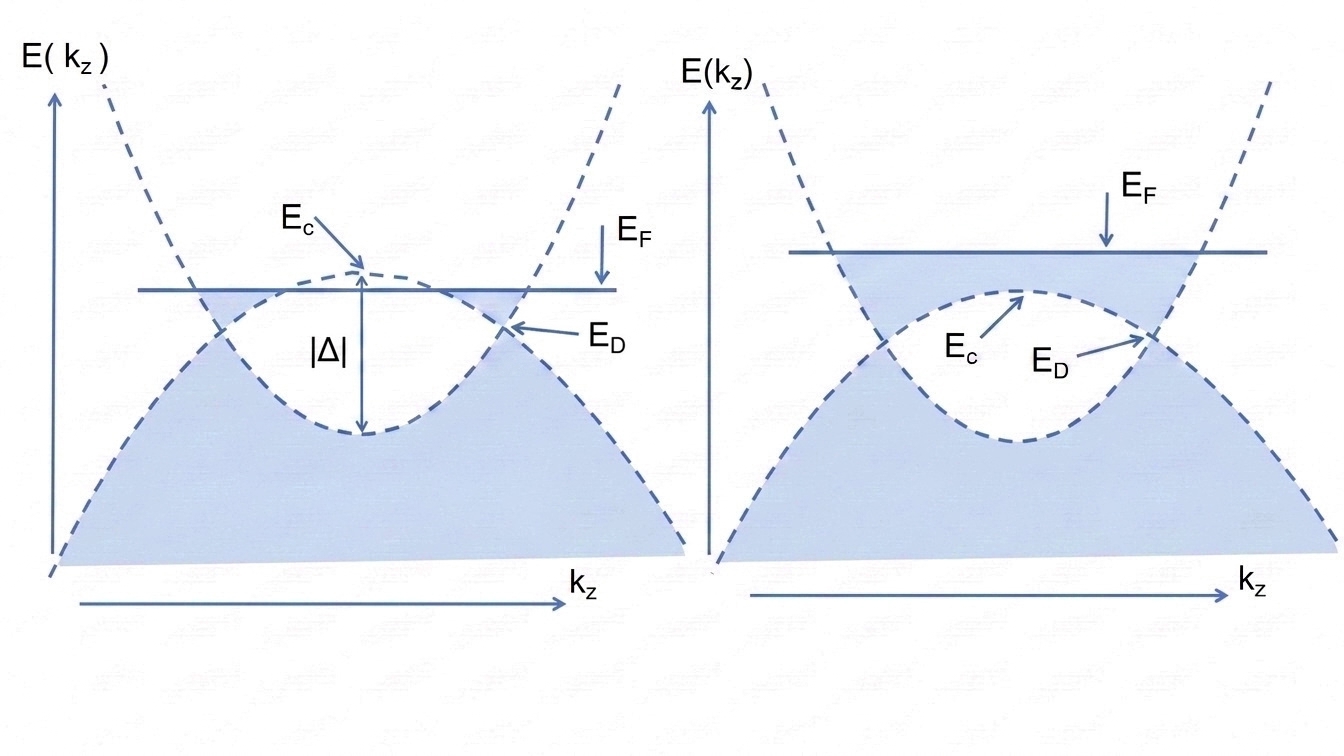}%%%
\caption{\label{Fig1}%%%
The energy diagram of a semimetal of the $\alpha$-Sn-type in the DSM phase in the presence of the tensile strain applied along the normal to the film (z-axis). Two different locations of the Fermi level near the critical energy are shown. For an external quasi-classical magnetic field directed along the plane and in the absence of the magnetic breakdown, the number of pockets at the Fermi surface is  abruptly changed from two (left) to one (right) at the critical energy $E_c$. Occupied states are shaded. 
}%%%
\end{figure}%%%

Fig. \ref{Fig1} presents the energy spectrum in the $k_z$-direction  of semimetal material in the DSM phase. One of the examples is the $\alpha$-Sn film grown on the CdTe substrate, the z-axis is being perpendicular to the film surface.  A tensile
uniaxial strain along the normal to the film induces an overlap between the inverted light-holes (invLH) and the heavy-holes (HH) bands of the unstrained material, which creates a pair of Dirac points at $\vec {k} = (0, 0, \pm k_D)$, characteristic of a
Dirac semimetal.
We consider the location of the Fermi level above the Dirac energy $E_D=\gamma k_D^2$.  The other characteristic energy is 
the saddle energy at $\vec{k}=0$:
$E_c=2\tg k_D^2$. 
Here $\gamma, \tg$ are the Luttinger parameters which determine the energy spectrum within the Luttinger Hamiltonian, see Eq. \ref{Luttinger}, and for the case of inverted bands one has $2\tg >\gamma>0$, therefore $E_c >E_D$. 

We consider SdH oscillations in an external classical magnetic field directed 
along the $y$-axis (within the plane).  The extremal cross section of the Fermi surface by the plane perpendicular to the magnetic field direction corresponds to $k_y=0$ value, and we need to consider the quasi-classical electron trajectory within the $k_x-k_z$ plane. The area of this trajectory determines the frequency of the SdH oscillations. 
The aim is to determine the area enclosed by the level curve (this problem is solved in Appendix \ref{A}) and to understand how the geometry changes as the Fermi energy $E_F$ is varied.

A central point is that there are two distinct regimes (see Fig. \ref{Fig1}):
\begin{equation}
 E_D=\gamma k_D^2<E_F<E_c=2\tg k_D^2,
\,\,\, \text{and}\,\, 
E_F>E_c.
\label{eq:two-regimes}
\end{equation}
In the first regime, the level set consists of two disjoint closed curves, or pockets, around the two minima.  At $E_F=E_c$, the pockets touch at the origin.  Above this energy, they merge into a single connected closed curve.

Thus, one has the topology change at the critical energy $E_c$. 
Below $E_c $  there are two disconnected, identical pockets.
Each pocket has area $A_{\rm pocket} = A_{\rm tot}/2$.
Therefore the SdH oscillation frequency coming from either pocket is
\begin{equation}
F^{(\rm low)} = \frac{\hbar}{2\pi e}\,A_{\rm pocket} = \frac{\hbar}{2\pi e}\frac{A_{\rm tot}}{2}.
\label{singleF}
\end{equation}

In addition there is a twofold “pocket degeneracy” (and usually spin degeneracy), so the density of states carries a factor of 4, but {\it the frequency itself is set by the single-pocket area}.

Immediately above $E_c$
the two pockets have merged into one single connected sheet whose area is the continuous total area $A = A_{\rm tot}$.
The frequency of this sheet is therefore
\begin{equation}
 F^{(\rm high)} = \frac{\hbar}{2\pi e}\,A_{\rm tot} = 2\, F^{(\rm low)}.
\label{totF}
\end{equation}
Because the total area $A_{\rm tot}(E)$ is continuous through the critical energy, the frequency jumps by a factor of exactly 2 at the topology change (if one neglects the magnetic breakdown near the critical energy $E_c$).

Right at $E_c$ the two lobes touch at a single point (the saddle). The area of each lobe is still $A_{\rm crit}/2$, so the frequency remains the “low-energy” value; the jump occurs as soon as the sheets become connected.
In a real experiment one may also see a change in the number of frequencies (two identical frequencies $\rightarrow$ one frequency of twice the value) and a change in the overall degeneracy factor that multiplies the amplitude (4 $\rightarrow $ 2).
The continuity of the total area does not protect the continuity of $F$; the topological reconnection of the sheets doubles the area that belongs to a single oscillating orbit.

We notice that the phenomenon described above (doubling of the frequency) exists for the orientation of magnetic field within the plane.  When magnetic field is directed along the normal to the film this effect does not occur (this case is considered in Appendix \ref{D}). 
 In addition, it does not occur in the topological insulator phase of the considered system, when the opposite sign of the applied strain leads to an opening of the gap between invLH and HH bands.

\section{Problem and assumptions}
\subsection{Particle spectrum}
The low-energy physics of the $\Gamma_8$ multiplet is most
accurately described by the Luttinger Hamiltonian \cite{Bir,Winkler} (we use a spherical approximation):
\begin{equation}
\hat{H}=(\gamma +\frac{5}{2}\tilde\gamma)k^2-2\tilde\gamma (\vec{k}\cdot\vec{J})^2 +\frac{|\Delta|}{2}(J_z^2-\frac{5}{4}). 
\label{Luttinger}
\end{equation}
Here $k^2=k_z^2+k_{||}^2$, $k_{||}^2=k_x^2+k_y^2$, $k_z$ is the wave vector along the normal to the film, $\vec{k}_{||}$ is the wave vector within the plane, $J_x, J_y, J_z$ are the
spin-3/2 matrices, $\gamma >0, \tilde \gamma >0$ are the Luttinger parameters in units of $\hbar^2/2m_0$,  $m_0$ is the bare electron mass, and  $\Delta <0$ is the "negative gap" due to a uni-axial tensile strain along the z-axis. 
The Luttinger parameters determine the effective masses of the light and heavy holes.   In the absence of strain (at $\Delta=0$) 
the spectrum is: 
\begin{equation}
E_{l,h}=(\gamma \pm 2 \tilde \gamma)(k_z^2+k_{||}^2),\,\,  (\gamma +2 \tilde \gamma)>0, \,\, (\gamma - 2 \tilde \gamma)<0. 
\label{bulk}
\end{equation}
The particle spectrum obtained with the help of Eq. \ref{Luttinger} has the form \cite{Khaetskii}
\begin{equation}
E_{l,h}=\gamma (k_z^2+k_{||}^2)\pm 2\tilde \gamma\sqrt{(k_z^2-k_D^2)^2+ k_{||}^2(k_{||}^2+2k_z^2+k_D^2)}.
\label{spectrum}
\end{equation}
 
Dirac points in the z-direction $(k_z=\pm k_D)$ are given by 
\begin{equation}
k_D^2=|\Delta|/4\tilde\gamma.
\label{k_D}
\end{equation}
 We assume that magnetic field is along the $y$-axis (within the plane), the extremal cross section of the Fermi surface by the plane perpendicular to the magnetic field direction corresponds to $k_y=0$ value. We consider the case 
$E_F>E_D=\gamma k_D^2$ and therefore it is enough to 
consider the level curve
\begin{equation}
E=\gamma (k_z^2+k_x^2)+2\tilde \gamma\sqrt{(k_z^2-k_D^2)^2+ k_x^2(k_x^2+2k_z^2+k_D^2)}.
\label{eq:original-level-set}
\end{equation}
This expression is valid at both $k_z <k_D$ and $k_z >k_D$.
For $k_x^2+k_z^2\ll k_D^2$ one has
\begin{align}
E(k_x,k_z)
={}&
E_c
+(\gamma+\tg)k_x^2
-(2\tg-\gamma)k_z^2
+O\!\left(\frac{(k_x^2+k_z^2)^2}{k_D^2}\right).
\label{eq:saddle-expansion}
\end{align}
Since $
\gamma+\tg>0, \, (2\tg-\gamma) >0,$
the energy increases away from the origin in the $k_x$ direction and decreases in the $k_z$ direction.  
The saddle-point energy is $E_c=2\tg k_D^2=|\Delta|/2.$

\section{Magnetic Breakdown near the Lifshitz Critical Energy
$E_c$}
The doubling of the SdH frequency described above happens in the ideal classical case when the quantum tunneling (magnetic breakdown) near the critical energy is  neglected altogether. Taking it into account smears the abrupt jump in the frequency. This phenomenon occurs within some characteristic energy strip near $E_c$.   

\subsection{Characteristic energy strip for magnetic breakdown near \(E_c\)}

Near the saddle the local expansion of the dispersion is given by Eq. \ref{eq:saddle-expansion}
$$
\delta=E_F-E_c
\simeq(\gamma+\tilde\gamma)k_x^2-(2\tilde\gamma-\gamma)k_z^2.
$$
This is a hyperbolic saddle with effective-mass parameters
\begin{equation}
\frac1{2m_1}=\frac{1}{\hbar^2}(\gamma+\tilde\gamma),\qquad
\frac1{2m_2}=  \frac{1}{\hbar^2}(2\tilde\gamma-\gamma).
\label{masses}
\end{equation}

The tunneling probability between the two arms of the orbit is controlled by the dimensionless parameter \cite{Landau9}
\begin{equation}
\mu=\sqrt{m_1 m_2}\,\delta\,\ell_B^2/\hbar^2,
\label{mu}
\end{equation}
where $l_B=\sqrt{\hbar c/eB} $ is the magnetic length. 

Consequently the energy window about \(E_c\) in which magnetic breakdown is important is
\begin{equation}
|E_F-E_c|
\;\lesssim\; \frac{1}{l_B^2}\sqrt{(\gamma+\tilde\gamma)(2\tilde\gamma-\gamma)}.
\label{eq:strip}
\end{equation}
(The precise numerical prefactor is of order unity.)

Therefore one can notice the key features of the strip: its width is linear in $B $ and it collapses to zero as $B\to 0$, recovering the sharp classical Lifshitz transition.
Inside the strip one observes hybridized orbits, combination frequencies and characteristic amplitude modulations; outside it the ordinary semiclassical orbits are recovered.

Let us estimate the max magnetic field $B_c$ which corresponds to the condition that the strip width is still smaller than the energy $(E_c-E_D)$, see Fig. \ref{Fig1}, for the case of $\alpha$-Sn.  
The condition is 
\begin{equation}
\left (\frac{\hbar^2}{2m_0\, l_B^2}\right )\sqrt{(\gamma+\tilde\gamma)(2\tilde\gamma-\gamma)} <\frac{(2\tilde\gamma-\gamma)}{4\tilde \gamma} |\Delta|, 
\label{strip_condition}
\end{equation}
and $ \gamma $, $\tilde\gamma $ here are just dimensionless numbers. Using $\gamma =16$, $\tilde\gamma =10$, \cite{Groves} we obtain  $1.7\, T<B_c<3.4 \, T$ for the values of  $|\Delta|$ in the interval   $ 10\, meV <|\Delta|<20\, meV$.

\subsection{Oscillatory resistivity inside the breakdown region}

Near \(E_c\) the two semiclassical orbits are coupled by tunneling. The  reflection and transmission probabilities are
\[
|R|^2=\frac1{1+e^{2\pi\mu}},\qquad
|T|^2=1-|R|^2,
\]
with \(\mu\) defined above.

The oscillatory part of the resistivity then contains two families of terms: individual-pocket orbits with frequencies $F$, weighted by \(|R|^2\) and 
 magnetic-breakdown (hybridized) orbits with frequency $2F$, weighted by \(|T|^2\).
We ignore here interference terms arising from coherent multiple tunneling events, containing higher powers of \(T\) and \(R\).

The oscillatory resistivity inside the breakdown window takes the schematic form
\begin{eqnarray}
\frac{\delta\rho_{\rm osc}}{\rho}
&\propto
\sum_{p=1}^\infty
\Biggl[
2|R|^2\,A_F^{(p)}
\cos\Bigl(2\pi p\frac{F}{B}+\phi\Bigr)  \nonumber \\
&\qquad 
+|T|^2\,A_{2F}^{(p)}
\cos\Bigl(2\pi p\frac{2F}{B}+\phi_{\rm MB}\Bigr)
\Biggr],
\label{interference}
\end{eqnarray}
where the coefficients \(A^{(p)}\) still contain the ordinary Lifshitz--Kosevich thermal reduction factor
\[
R_T=\frac{pX_T}{\sinh(pX_T)},\quad
X_T=\frac{2\pi^2 k_B T m^*}{\hbar e B},
\]
the Dingle factor \(R_D\), the spin factor \(R_S\), and the curvature prefactor
\begin{equation}
\frac{1}{\sqrt{\bigl|d^2A/dk_y^2\bigr|_{k_y=0}}}.
\end{equation}
Here \(A(k_y)\) is the extremal cross-sectional area of the Fermi surface in the plane perpendicular to the magnetic field (here taken along the \(y\)-direction).

{\it Thus one can indicate the following limiting regimes}:

1)  Far below \(E_c\):
\(|T|^2\to  0\), \(|R|^2\to1\) \(\to\) only the frequency \(F\) survives.

2)  Far above \(E_c\): 
\(|T|^2\to1\), \(|R|^2\to 0\) \(\to\) only the frequency \(2F\) survives.

3) Inside the breakdown strip (\(|\mu|\sim1\)): both \(F\) and \(2F\) are simultaneously visible and their relative amplitudes vary rapidly with \(B\) and with \((E_F-E_c)\).

Near the Lifshitz critical energy \(E_c=2\tilde\gamma k_D^2\) the second derivative diverges logarithmically (see Appendix \ref{C} for the details):
\begin{equation}
\biggl|\frac{d^2A}{dk_y^2}\biggr|
\sim
2\sqrt{\frac{\gamma+\tilde\gamma}{2\tilde\gamma-\gamma}}
\,\ln\frac{E_0}{|E_F-E_c|}.
\end{equation}
Consequently the curvature factor vanishes:
\begin{equation}
\frac{1}{\sqrt{|A''|}}
\;\sim\;
\frac{1}{\sqrt{\ln\bigl(E_0/|E_F-E_c|\bigr)}}
\to 0
\end{equation}
as \(E_F\to E_c\).

There is therefore a weak suppression of the oscillation amplitude arising from the curvature prefactor (of no practical importance, see the corresponding discussion in Appendix \ref{C}). The dominant non-analytic behavior near the transition is carried by the cyclotron mass (or density of states), derived in Appendix \ref{B}
\begin{equation}
m^*\propto\frac{\partial A}{\partial E}\;\sim\;\ln\frac{E_0}{|E_F-E_c|},
\end{equation}
which strengthens the thermal damping factor \(R_T\).

% -------------------------------
\section*{Appendix}
\appendix

\setcounter{equation}{0}

\section{Polar representation, radial equation and areas of the cross-sections}
\label{A}

Introduce polar coordinates in the $(k_x,k_z)$ plane,
\begin{equation}
k_x=r\cos\theta,
\qquad
k_z=r\sin\theta.
\label{eq:polar}
\end{equation}
Then $
k_x^2+k_z^2=r^2$. 
Thus, the level-set equation becomes
\begin{equation}
E=\gamma r^2
+2\tg\sqrt{
(r^2-k_D^2)^2+3k_D^2r^2\cos^2\theta}.
\label{eq:polar-level-set}
\end{equation}
Since the square root is nonnegative, every physical solution must satisfy
$E-\gamma r^2\ge0.$
Squaring Eq.~\eqref{eq:polar-level-set} gives
\begin{align}
(4\tg^2-\gamma^2)r^4 +\nonumber 
&
\left[
2\gamma E
+4\tg^2k_D^2(3\cos^2\theta-2)
\right]r^2 \\
+4\tg^2k_D^4-E^2
=0.
\label{eq:quadratic-r2}
\end{align}
This is a quadratic equation for $r^2$.  Its discriminant is
\begin{align}
D(\theta)
=
\left[
2\gamma E
+2\tg E_c(3\cos^2\theta-2)
\right]^2 \nonumber \\
-4(4\tg^2-\gamma^2)
(E_c^2-E^2).
\label{eq:discriminant}
\end{align}
Therefore, the two algebraic roots are
\begin{align}
r_\pm^2(\theta)
={}&
\frac{
-
\left[
2\gamma E
+2\tg E_c(3\cos^2\theta-2)
\right]
\pm\sqrt{D(\theta)}
}
{2(4\tg^2-\gamma^2)}.
\label{eq:radial-roots}
\end{align}
$4\tg^2-\gamma^2>0$. 
The last two formulas are presented in terms of $E_c$ energy for convenience.

\subsection{Case I: two disjoint pockets}

We now assume $E_D<E_F<E_c.$
Consider the upper pocket around $(0, k_D)$.  The polar angle $\theta$ is measured from the positive $k_x$ axis.  Rays with angles sufficiently close to the positive $k_z$ axis intersect the upper pocket, whereas rays closer to the $k_x$ axis do not.

Define $\theta_0$ as the first angle, measured upward from the positive $k_x$ axis, at which a ray from the origin touches the upper pocket.  Then the upper pocket is intersected by rays in the angular interval $\theta_0\le\theta\le\pi-\theta_0.$
For $\theta_0<\theta<\pi-\theta_0,$
the ray crosses the boundary twice, at $r_-(\theta)$ and $r_+(\theta)$.  At the limiting angle $\theta=\theta_0$, these two intersections merge.  It is given by
\begin{equation}
\theta_0
=
\arccos
\sqrt{
\frac{
2\tg E_c-\gamma E
-
\sqrt{
(4\tg^2-\gamma^2)
(E_c^2-E^2)
}
}
{3\tg E_c}
}.
\label{eq:theta0-explicit}
\end{equation}
Geometrically, the rays $\theta=\theta_0$ and $\theta=\pi-\theta_0$ are the two tangential rays from the origin to the upper pocket.  The corresponding rays shifted by $\pi$ delimit the lower pocket.

\subsubsection{Area of one pocket}

For each angle in the upper-pocket sector, the radial coordinate inside the pocket runs from $r_-(\theta)$ to $r_+(\theta)$.  Hence,
\begin{widetext}
\begin{align}
A_{\rm pocket}
&=
\int_{\theta_0}^{\pi-\theta_0}
\int_{r_-(\theta)}^{r_+(\theta)}
r\dd r\dd\theta
=
\frac12
\int_{\theta_0}^{\pi-\theta_0}
\left[r_+^2(\theta)-r_-^2(\theta)\right]
\dd\theta.
\label{eq:one-pocket-area-derivation}
\end{align}
\end{widetext}
 Thus, one can get 
\begin{equation}
A_{\rm pocket}=\frac{A_{\rm tot}}{2}
=
\frac{1}{4\tg^2-\gamma^2}
\int_{\theta_0}^{\pi/2}
\sqrt{D(\theta)}\dd\theta, 
\label{eq:pocket-area}
\end{equation}
where $A_{\rm tot}$ is the total area enclosed by both disconnected pockets. 
Let
$
E_F=E_D+\varepsilon,
\,
\varepsilon\to0^+.$
Each pocket shrinks to one of the minima, and we obtain
\begin{equation}
A_{\rm pocket}
=
\frac{
\pi\gamma \tg
}
{
\sqrt3 E_D(4\tg^2-\gamma^2)^{3/2}
}
(E-E_D)^2
+O\!\left[(E-E_D)^3\right].
%}.
\label{eq:pocket-area-near-minimum}
\end{equation}
Thus, the area is born quadratically above the minimum (Dirac) energy.

{\it At the critical level {$E_F=E_c$}} the limiting critical angle satisfies
\begin{equation}
\cos^2\theta_c
=
\frac{2\tg-\gamma}{3\tg}.
\label{eq:theta-critical}
\end{equation}
Then one obtains
%\begin{widetext}
\begin{equation}
\begin{aligned}
A_{\rm crit}
=
\frac{4\tg k_D^2}{4\tg^2-\gamma^2}
\Bigg[
&\sqrt{(2\tg-\gamma)(\tg+\gamma)}
+(\tg-2\gamma)
\arcsin
\sqrt{\frac{2\tg-\gamma}{3\tg}}
\Bigg].
\end{aligned}
\label{eq:critical-area}
\end{equation}
%\end{widetext}
This is the area of the two touching lobes together.  Each lobe has area $A_{\rm crit}/2$.

\subsection{Case II: one connected curve}

We now assume  $E>E_c.$
The physical boundary is the positive root
$
r_+^2(\theta)$, 
and the enclosed area is
\begin{equation}
A
=
\frac12
\int_0^{2\pi}
r_+^2(\theta)\dd\theta,
\label{eq:case2-area-basic}
\end{equation}
which can be transformed to 
\begin{widetext}
\begin{equation}
\begin{aligned}
A
={}&
\frac{1}{4(4\tg^2-\gamma^2)}
\Bigg\{
\int_0^{2\pi}
\Bigg[
\left\{
2\gamma E
+2\tg E_c (3\cos^2\theta-2)
\right\}^2
+4(4\tg^2-\gamma^2)
(E^2-E_c^2)
\Bigg]^{1/2}
\dd\theta
-4\pi(\gamma E-\frac{\tg}{2} E_c)
\Bigg\}.
\end{aligned}
\label{eq:case2-area-integral}
\end{equation}
\end{widetext}

The enclosed area is continuous through the topology change:
$\lim_{E\to E_c-0}A_{\rm tot}(E)
= A_{\rm crit}
=\lim_{E\to E_c+0}A(E).$

\section{Nonanalytic behavior near the critical energy $E_c$}
\label{B}
Although the area is continuous at $E=E_c$, it is not analytic there.  The saddle expansion Eq. \eqref{eq:saddle-expansion} gives
the local form
\begin{equation}
\delta
\simeq
(\gamma+\tg)k_x^2-(2\tg-\gamma)k_z^2, \,\,\, with \,\,\,  \delta=E-E_c.
\label{eq:local-saddle-level}
\end{equation}
Introduce
\begin{equation}
X=\sqrt{\gamma+\tg}\,k_x,
\qquad
Z=\sqrt{2\tg-\gamma}\,k_z.
\end{equation}
Then the singular part of the local area is controlled by
\begin{equation}
\delta=X^2-Z^2,
\end{equation}
with Jacobian
\begin{equation}
\dd k_x\dd k_z
=
\frac{\dd X\dd Z}
{\sqrt{(\gamma+\tg)(2\tg-\gamma)}}.
\end{equation}
The derivative of the enclosed area with respect to energy therefore contains the standard two-dimensional saddle-point logarithm,
\begin{equation}
\frac{\dd A}{\dd E}
=
\frac{1}
{\sqrt{(\gamma+\tg)(2\tg-\gamma)}}
\ln \frac{E_0}{|\delta|}
+O(1),
\label{eq:dA-log}
\end{equation}
where $E_0$ is a nonuniversal energy scale fixed by the global shape of the contour (see also Eq. \ref{cutoff} in the Appendix \ref{C} and the discussion there).  Integrating with respect to $E$ gives the leading nonanalytic contribution
\begin{equation}
A(E)
=
A_{\rm crit}
+
\frac{\delta}
{\sqrt{(\gamma+\tg)(2\tg-\gamma)}}
\ln \frac{E_0}{|\delta|}
+O(\delta).
\label{eq:critical-area-nonanalyticity}
\end{equation}
Here, $A(E)$ means the total area of the two pockets for $\delta<0$ and the area of the connected region for $\delta>0$.

Thus, from below,
\begin{align}
A_{\rm tot}(E)
={}&
A_{\rm crit}
-
\frac{E_c-E}
{\sqrt{(\gamma+\tg)(2\tg-\gamma)}}
\,
\ln \frac{E_0}{E_c-E}
+O(E_c-E),
\label{eq:critical-below-asymptotic}
\end{align}
whereas, from above,
\begin{align}
A(E)
={}&
A_{\rm crit}
+
\frac{E-E_c}
{\sqrt{(\gamma+\tg)(2\tg-\gamma)}}
\,
\ln \frac{E_0}{E-E_c}
+O(E-E_c).
\label{eq:critical-above-asymptotic}
\end{align}
The area itself is continuous, but its derivative diverges logarithmically at the saddle-point merger.

\section{Second Derivative of the Cross-Sectional Area at the Extremal Plane $k_y=0$}

\label{C}

Consider the dispersion
\begin{equation}
E=\gamma(k_z^2+k_\parallel^2)+2\tilde\gamma\sqrt{(k_z^2-k_D^2)^2+k_\parallel^2(k_\parallel^2+2k_z^2+k_D^2)},
\end{equation}
with \(\gamma>0\), \(\tilde\gamma>0\), \(2\tilde\gamma-\gamma>0\) and \(k_\parallel^2=k_x^2+k_y^2\). Let \(A(E_F,k_y)\) be the area of the constant-energy cross-section cut by the plane of fixed \(k_y\). We evaluate
$d^2A/dk_y^2|_{k_y=0}
$ for \(E_F>E_D=\gamma k_D^2\). Because \(A\) is even in \(k_y\), one has
$ dA/dk_y=2k_y \partial A/\partial\kappa, \, \kappa=k_y^2
$, and therefore $d^2A/dk_y^2|_{k_y=0}=2\partial A/\partial\kappa|_{\kappa=0}.
$

\subsection{Connected regime: \(E_F>E_c=2\tilde\gamma k_D^2\)}

In this regime the algebraic equation for \(u=k_\parallel^2\) possesses a single positive root \(u_+(k_z)\). The chord length at fixed \(k_z\) is \(2\sqrt{u_+-\kappa}\), and
\begin{equation}
\left.\frac{d^2A}{dk_y^2}\right|_{k_y=0}
=-2\int\frac{dk_z}{\sqrt{u_+(k_z;E_F)}}
=-2\int\frac{dk_z}{k_x(k_z;E_F)},
\label{eq:A2-conn}
\end{equation}
where the integral runs over the whole support of the connected contour and \(k_x>0\) denotes the positive branch.

Parametrizing the contour in polar coordinates \(k_x=r(\theta)\cos\theta\), \(k_z=r(\theta)\sin\theta\) converts the integral into
\begin{equation}
\int\frac{dk_z}{k_x}
=\pi+12\tilde\gamma E_c \int_0^{\pi/2}\frac{\sin^2\theta}{\sqrt{D(\theta)}}\,d\theta,
\end{equation}
with the discriminant $D(\theta)$ given by Eq. \ref{eq:discriminant}. 
Consequently
\begin{equation}
\left.\frac{d^2A}{dk_y^2}\right|_{k_y=0}
=-2\pi-24\tilde\gamma E_c \int_0^{\pi/2}\frac{\sin^2\theta}{\sqrt{D(\theta)}}\,d\theta.
\end{equation}

\subsection{Asymptotic behavior as \(E_F\to E_c^+\)}
\label{C_cutoff}
Let $
\delta=E_F-E_c\to 0^+.$
The contour develops a narrow neck at the origin. Inside the neck the local expansion quoted above remains valid, and the right-hand branch reads
\[
k_x=\sqrt{\frac{\delta+(2\tilde\gamma-\gamma)k_z^2}{\gamma+\tilde\gamma}}.
\]
The integral \(I=\int dk_z/k_x\) therefore receives a logarithmically divergent contribution from the neck:
\begin{align*}
I
&=\sqrt{\frac{\gamma+\tilde\gamma}{2\tilde\gamma-\gamma}}
\int\frac{d\zeta}{\sqrt{1+\zeta^2}}
+\text{(regular part)}\\
&=\sqrt{\frac{\gamma+\tilde\gamma}{2\tilde\gamma-\gamma}}\,\ln \frac{(2\tilde\gamma-\gamma)k_D^2}{\delta}+O(1),
\end{align*}
where \(\zeta=k_z\sqrt{(2\tilde\gamma-\gamma)/\delta}\). 
Hence the second derivative admits the asymptotic expansion
\begin{equation}
\left.\frac{d^2A}{dk_y^2}\right|_{k_y=0}
=-2\sqrt{\frac{\gamma+\tilde\gamma}{2\tilde\gamma-\gamma}}\,\ln \frac{(2\tilde\gamma-\gamma)k_D^2}{E_F-E_c}
\label{cutoff}
\end{equation}
as \(E_F\rightarrow E_c\). 
Note that for small ratio $\beta \ll 1$ of bulk masses of light and heavy holes,  $\beta=m_l/m_h\equiv (2\tilde\gamma-\gamma)/(2\tilde\gamma+\gamma)$, the cut-off energy 
$(2\tilde\gamma-\gamma)k_D^2=E_c-E_D$
in $\ln$-function  in 
Eq. \ref{cutoff} is order of $\beta |\Delta|$, where we have used Eq. \ref{k_D}. This quantity is only $\simeq 1 \, meV$ for the case of 
$\alpha$-Sn film grown on the CdTe substrate ($\beta \approx 1/9$ for $\alpha$-Sn). Thus, the logarithmical divergence in Eq. \ref{cutoff}  should not be taken too seriously in a real experimental situation. 

\section{Magnetic field is parallel to the z-axis (normal to the film)}
\label{D}
Though for the orientation of the magnetic field parallel to the z-axis the abrupt jump of the SdH frequency does not occur, we still describe this case here. 
Three-dimensional dispersion is 
\begin{equation}
E=\gamma(k_z^2+k_\parallel^2)+2\tilde\gamma\sqrt{(k_z^2-k_D^2)^2+k_\parallel^2(k_\parallel^2+2k_z^2+k_D^2)},
\label{3D}
\end{equation}
where \(k_\parallel^2=k_x^2+k_y^2\). 
Extremal cross-sections of the Fermi surface by planes perpendicular to the $z$-axis occur at those values of $k_z$ for which there exist points on the Fermi surface satisfying
$
v_z=\partial E/\partial k_z=0. $
Differentiating the dispersion gives
\begin{equation}
\frac{\partial E}{\partial k_z}=2k_z\cdot\frac{\gamma S+2\tilde\gamma(k_z^2-k_D^2+k_\parallel^2)}{S},  
\label{v_z}
\end{equation}
where 
$$ S=\sqrt{(k_z^2-k_D^2)^2+k_\parallel^2(k_\parallel^2+2k_z^2+k_D^2)}.$$
One solution is $k_z=0.$

\subsection{Shubnikov-de Haas Frequency at $k_z=0$}
\label{D1}
When \(k_z=0\) the three-dimensional dispersion reduces to
\begin{equation}
E=\gamma\,k_\parallel^2+2\tilde\gamma\sqrt{k_D^4+k_\parallel^2(k_\parallel^2+k_D^2)},
\label{eq:eps-kz0}
\end{equation}
Let \(u=k_\parallel^2\). The physical root (the unique positive solution that also satisfies \(E>\gamma u\)) is
\begin{equation}
u(E)=\frac{\gamma E+\tilde\gamma E_c-2\tilde\gamma\sqrt{E^2+E E_D+E_D^2-(3/4)E_c^2}}{\gamma^2-4\tilde\gamma^2},
\label{eq:u-eps}
\end{equation}
where $E_c=2\tg k_D^2, \,\, E_D=\gamma k_D^2$. 
The constant-energy contour in the \(k_z=0\) plane is a circle of area \(A=\pi u(E)\).  
The corresponding Shubnikov-de Haas frequency is therefore
\begin{equation}
F(E)
=\frac{\hbar}{2e}\cdot \frac{\gamma E+\tilde\gamma E_c-2\tilde\gamma\sqrt{E^2+E E_D+E_D^2-(3/4)E_c^2}}{\gamma^2-4\tilde\gamma^2}.
\label{eq:BF}
\end{equation}

The function \(E(u)\) defined by~\eqref{eq:eps-kz0} is strictly increasing in \(u\), with a global minimum at \(u=0\): $E(u=0)=E_c. $
Hence a real positive Fermi wave-vector (and a well-defined frequency $F$) exists if and only if
$E_F\ge E_c.$
At the lower boundary one has \(u=0\) and consequently \(F=0\).

 Thus one has the following physical pattern of the SdH oscillations associated with this particular cross-section, $k_z=0$.   For $E_F \le E_c$ they do not exist, then starting from energy $E_c$ the oscillation frequency continuously increases with the Fermi energy from the initial value $F=0$.  
There are no any jumps in frequency. 

\subsection{Other values of $k_z$ (vanishing of the second factor)}
\label{D2}
The second factor in Eq. (\ref{v_z}) vanishes when
\begin{equation}
\gamma S=2\tilde\gamma(k_D^2-k_z^2-k_\parallel^2)
\label{eq:locus-cond}
\end{equation}
(necessarily requiring $k_\parallel^2+k_z^2<k_D^2$).
Substituting the relation~\eqref{eq:locus-cond} into the original dispersion yields
\begin{equation}
E=E_D+k_D\sqrt{3(4\tilde\gamma^2-\gamma^2)}\,k_\parallel.
\label{eq:eps-kpar}
\end{equation}

At fixed energy $E$ the intersection of the locus with the constant-energy surface consists of two circles (one in each half-space $k_z>0$ and $k_z<0$) of radius
\[
k_\parallel(E)=\frac{E-E_D}{k_D\sqrt{3(4\tilde\gamma^2-\gamma^2)}}.
\]
The area enclosed by each of those circles (i.e.\ the extremal cross-sectional area of a Fermi-surface pocket for $\mathbf{B}\parallel\hat{z}$) is
\begin{equation}
A(E)=\frac{\pi k_D^2}{3} \frac{(E-E_D)^2}{(E_c^2-E_D^2)}.
\label{eq:area}
\end{equation}
The locus exists only for energies in the closed interval $
E_D \le E\le E_{\rm max}$,  where 
\begin{align*}
E_{\rm max}
&=E_D+\sqrt{3(E_c^2-E_D^2)}
\sqrt{\frac{2(4\tilde\gamma^2-\gamma^2)}{\gamma^2+8\tilde\gamma^2+\gamma\sqrt{3(16\tilde\gamma^2-\gamma^2)}}}.
\end{align*}
Note that $E_{\rm max} > E_c$. The corresponding condition is 
\begin{equation}
1<\frac{\sqrt{6}(2\tilde\gamma+\gamma)}{\sqrt{\gamma^2+8\tilde\gamma^2+\gamma\sqrt{3(16\tilde\gamma^2-\gamma^2)}}}
\label{condition}
\end{equation}
This condition is satisfied for any practical values of $\beta=m_l/m_h$. For example, for $\beta \ll 1$ it means $1<2$. For $\beta=1/3 $ (when $\gamma=\tilde \gamma$) it means 
$1<3\sqrt {5}$. 
 
The SdH oscillations associated with this cross-section start with a zero frequency from the Fermi energy equal to $E_D$, and exist up to the energy $E_{\rm max}$ without any abrupt variations of the SdH frequency. In particular, nothing happens when $E_F$ crosses the $E_c$ level. As we found out in previous subsection \ref{D1}, at energy $E_c$ the other oscillation with $F\to 0$,  associated with the cross-section $k_z=0$, is  just added to the oscillation in question.


\begin{thebibliography}{99}
\bibitem{Polacz}
J. Polaczy{\'n}ski, G. Krizman, A. Kazakov, B. Turowski, J. B. Ortiz, R. Rudniewski, T. Wojciechowski, P. Dlu{\.z}ewski, M. Aleszkiewicz, W. Zaleszczyk,
B. Kurowska, Z. Muhammad, M. Rosmus, N. Olszowska, L.-A. de Vaulchier, Y. Guldner, T. Wojtowicz, and V. V. Volobuev, 3D topological semimetal phases of
strained $\alpha$-Sn on insulating substrate, Materials Today {\bf 75}, 135–148 (2024).
\bibitem{Phan}
S. Phan, A. Kogan, J. Thompson, T. Johnson, A. Khaetskii, and A. Kiefer, Negative magnetoresistance in strained $\alpha$-Sn
and $\alpha$-SnGe films in an in-plane magnetic field, under consideration by Phys. Rev. Materials (2026); arXiv:2604.26168.
\bibitem{Adler}
S. L. Adler, Axial-vector vertex in spinor electrodynam-
ics, Physical Review {\bf 177}, 2426 (1969).
\bibitem{Bell}
 J. S. Bell and R. Jackiw, A PCAC puzzle: $\pi$0 $\rightarrow  \gamma \gamma $ in
the $\sigma$-model, Nuovo Cimento {\bf A 60}, 47 (1969).
\bibitem{Basnet}
R. Basnet, D. Upreti, T. T. McCarthy, Z. Ju, A. M. McMinn, M. M. Sharma, Y.-H. Zhang, and J. Hu,
Magneto-transport study on Sn-rich $Sn_{1-x}Ge_x$  thin films enabled by CdTe buffer layer, J. Vac. Sci. Technol. B {\bf 42},
042210 (2024).
\bibitem{Li}
B. Li, Y. Ding, J. Yao, X. Fan, G. Liu, Y.-B. Chen, J. Zhou, H. Lu, and Y.-F. Chen, Chiral anomaly in doped $\alpha$-Sn films by Fermi level tuning, Appl. Phys. Lett. {\bf 126},
093101 (2025). 
\bibitem{Burkov}
A. A. Burkov, Chiral anomaly and diffusive magneto-
transport in Weyl metals, Phys. Rev. Lett.  {\bf 113}, 247203 (2014).
\bibitem{Spivak}
D. T. Son and B. Z. Spivak, Chiral anomaly and classical
negative magnetoresistance of Weyl metals, Phys. Rev.
B {\bf 88}, 104412 (2013).
\bibitem{Lifshitz}
I. M. Lifshitz, Anomalies of electron characteristics of a metal in the high pressure region, Sov. Phys. JETP {\bf 11}, 1130 (1960) (Zh. Eksp. Teor. Fiz. {\bf 38}, 1569 (1960)). 
\bibitem{Bir} 
G. Bir and G. E. Pikus, Symmetry and Strain-induced Effects in Semiconductors, John-Wiley and Sons, Chichester (1974). 
\bibitem{Winkler}
R. Winkler, Spin–Orbit Coupling Effects in Two-Dimensional Electron and Hole Systems, Springer-Verlag, Berlin (2003).
 \bibitem{Khaetskii}
A. Khaetskii, V. Golovach, and A. Kiefer,  Revisiting the
physical origin and nature of surface states in inverted-band
semiconductors, Phys. Rev. B {\bf 105}, 035305 (2022). 
\bibitem{Landau9}
E.M. Lifshitz and L.P. Pitaevskii, Statistical Physics, Part 2,  Vol. 9 of The Course of Theoretical Physics, Pergamon Press, 1980. 
\bibitem{Groves}
S. H. Groves, C.R. Pidgeon, A. W. Ewald, and R. J. Wagner,  Interband  magnetoreflection of $\alpha$-Sn,  J. Phys. Chem. Solids {\bf 31}, 2031 (1970). 


\end{thebibliography}
\end{document}